\documentclass[11pt,a4paper]{article}
\usepackage[T1]{fontenc}
\usepackage[utf8]{inputenc}
\usepackage{lmodern,microtype}
\usepackage{amsmath,amssymb,amsthm}
\usepackage{enumitem,booktabs,array}
\usepackage[margin=1in]{geometry}
\usepackage[hidelinks]{hyperref}

\newtheorem{theorem}{Theorem}[section]
\newtheorem{proposition}[theorem]{Proposition}
\newtheorem{lemma}[theorem]{Lemma}
\newtheorem{corollary}[theorem]{Corollary}
\newtheorem{conjecture}[theorem]{Conjecture}
\newtheorem{claim}[theorem]{Claim}
\theoremstyle{definition}
\newtheorem{definition}[theorem]{Definition}
\newtheorem{example}[theorem]{Example}
\newtheorem{question}[theorem]{Question}
\newtheorem{convention}[theorem]{Convention}
\theoremstyle{remark}
\newtheorem{remark}[theorem]{Remark}

\newcommand{\N}{\mathbb{N}}
\newcommand{\TT}{\mathcal{T}}
\newcommand{\T}{\mathsf{T}}
\newcommand{\HA}{\mathsf{HA}^{\omega}}

\newcommand{\nf}{\operatorname{nf}}
\newcommand{\eqf}{\operatorname{eq}}
\newcommand{\R}{\mathsf{R}}
\newcommand{\Sc}{\mathsf{S}}
\newcommand{\ite}[3]{\mathsf{if}\ #1\ \mathsf{then}\ #2\ \mathsf{else}\ #3}
\newcommand{\code}[1]{\ulcorner #1\urcorner}
\newcommand{\cs}[2]{\|#1\|_{#2}}
\renewcommand{\lg}{\operatorname{lg}}
\newcommand{\lea}{\mathrel{\le^{+}}}
\newcommand{\eqa}{\mathrel{=^{+}}}
\newcommand{\st}[1]{\textup{[\emph{#1}]}}

\title{Typed interpreters, proof length,\\ and a metric on programs}
\author{Konstantin Doubrovinski\thanks{University of Texas Southwestern Medical Center. Email: Konstantin.Doubrovinski@UTSouthwestern.edu}}
\date{December 2026}

\begin{document}
\maketitle

\begin{abstract}
In earlier work (arXiv:2508.02764), the distance between two programs computing the same partial recursive function was defined as the least $n$ such that the programs are linked by a chain of semantics-preserving total recursive interpreters of Kolmogorov complexity at most $n$. That metric puts all provably equal programs within bounded distance. We study an analogue in which programs and interpreters are terms of a type theory, such as G\"odel's System $\T$ or Martin-L\"of type theory, interpreters are certified by proofs, and a step costs its size relative to the two programs being compared; subterms may be copied but not computed. The resulting additive distance equals, up to a constant factor and logarithmic terms, the length of the shortest proof of equality given its statement, and an ultrametric version measures the depth of the best decomposition of such a proof. Padding is free, yet provably equal programs are not at bounded distance. We prove a collapse trilemma: a distance with cheap padding and cheap proof checking that satisfies the triangle inequality, or any relaxation of it, puts all provably equal programs within bounded distance. The typed distance is instead a cut metric: its triangle inequality holds up to the cost of stating the intermediate program, as in the cut rule. Proof length is invariant under change of encoding, and a feasible version defined by a universal polynomial-time decoder is invariant in the sense of time-bounded Kolmogorov complexity. Both metrics are instances of one definition based on justification systems; in both, interpreters can be replaced by their justifications, which is the walking lemma in the untyped case and the equality with proof length in the typed case. We also discuss comparison of type theories, oracles, and the interest of a lemma. Several results are sketched or conjectural and marked as such.
\end{abstract}

\tableofcontents

\section{Introduction}\label{sec:intro}

\subsection{Background}

When do two programs represent the same algorithm? Identifying programs that compute the same function is too coarse, and demanding syntactic identity is too strict \cite{BDG,Yanofsky}. In \cite{D}, an intermediate, quantitative answer was proposed. Fix an acceptable numbering $(\phi_i)$ of the unary partial recursive functions. A total recursive function $s$ is an \emph{interpreter} if $\phi_{s(i)}\cong\phi_i$ for every $i$, and for programs $i,j$ computing the same function,
\[
d(i,j)=\min\Bigl\{\max_{1\le m\le n}K(s_m)\Bigm| s_1,\dots,s_n\text{ interpreters},\ s_n(\cdots s_1(i)\cdots)=j\Bigr\},
\]
where $K$ is plain Kolmogorov complexity. This is an ultrametric, symmetric up to an additive constant, unbounded on every set of programs for a fixed function, invariant under change of numbering, and non-expanding under Turing functionals; it is computable from $\emptyset''$ but cannot be approximated with the halting problem as an oracle, and it has a characterisation by two extremal properties and an oracle theorem \cite{D}.

Its main weakness is the following consequence of the \emph{walking lemma} of \cite{D}: if $R$ is a recursively enumerable equivalence relation that only links programs computing the same function, then $d(i,j)\le K(R)+O(1)$ whenever $i\mathrel Rj$. Applied to the relation ``a fixed sound theory proves that $\phi_i\cong\phi_j$'', this puts all provably equal programs within a fixed distance, however long or deep the proof. The metric thus measures the logical strength needed to see that two programs agree, not the difficulty of seeing it.

The walking lemma uses three interpreters: one attaches a counter to a program, one increases the counter, and one reads the counter and replaces the program by the corresponding element of an enumeration. All three read the code of their argument. In a typed language, by contrast, a term of type $(\N\to\N)\to(\N\to\N)$ can only apply its argument. This paper studies what happens when interpreters are restricted in this way.

\subsection{Results}

We fix an admissible type theory $\TT$ (Definition~\ref{def:admissible}) as a parameter. Programs are closed normal terms of type $\N\to\N$, and interpreters are closed terms $t$ of type $(\N\to\N)\to(\N\to\N)$ with $t\,g\cong g$ for all $g$, certified by a proof in $\TT$. A step from $a$ to $b$ is an interpreter $t$ with $\nf(t\,a)=b$, and distances are defined by zigzags of steps. The cost of a step is measured relative to the two programs $p,q$ whose distance is sought: subterms of $p$ and $q$ may be copied by pointers, but nothing may be computed (Definition~\ref{def:condsize}).

\begin{enumerate}[label=(\roman*)]
\item The additive distance $d_{\mathrm{sum}}(p,q)$ equals, up to a constant factor and logarithmic terms, the length $L_{\TT}(p,q)$ of the shortest proof in $\TT$ that $p\cong q$, given the statement (Theorem~\ref{thm:sum}). An ultrametric version equals the depth of the best decomposition of such a proof (Theorem~\ref{thm:depth}).
\item Padding and other trivial rewrites are free (Proposition~\ref{prop:padding}), while $d_{\mathrm{sum}}$ is not bounded by any computable function of the sizes of the programs on provably equal pairs (Theorem~\ref{thm:nocollapse}).
\item A collapse trilemma (Theorem~\ref{thm:trilemma}): a distance with cheap padding and cheap proof checking that satisfies the ultrametric inequality, the triangle inequality, or any inequality $\rho(x,z)\le F(\rho(x,y),\rho(y,z))$, puts all provably equal programs within bounded distance. The typed distance avoids this by being a \emph{cut metric} (Definition~\ref{def:cutmetric}), whose triangle inequality holds up to the cost of stating the intermediate program; this is the cut rule of proof theory (Proposition~\ref{prop:cutL}).
\item A comparison theorem (Theorem~\ref{thm:compare}): the untyped metric is bounded by the typed one, via the map that turns terms into realizers; the comparison is strict exactly on provably equal pairs with long proofs (Theorem~\ref{thm:strict}).
\item Type theories are compared by simulations (Proposition~\ref{prop:sim}), and speed-up theorems appear as drops in distance (Claim~\ref{claim:speedup}).
\item An interpreter learns about a program only through its body and finitely many of its values (Lemma~\ref{lem:plug}). A function's values can supply syntax and proofs to interpreters; collapse can return only where such self-knowledge meets a reflection principle (Section~\ref{sec:channels}).
\item For an unconditioned variant, the oracle theorem of \cite{D} carries over, conditionally on a lower-bound conjecture: only computable oracles leave it unchanged (Theorem~\ref{thm:oracle}).
\item A common definition (Section~\ref{sec:common}): the untyped metric and the typed distances are instances of a metric defined by a \emph{justification system}, with two parameters, whether justifications are uniform or particular, and whether costs are conditioned on the endpoints. In both settings interpreters can be replaced by their justifications (Theorem~\ref{thm:justreplace}): in the untyped setting this is the walking lemma, in the typed setting it is the equality of distance with proof length and depth. Conditioning without proofs is trivial (Proposition~\ref{prop:condtrivial}), and the comparison theorem is a map of justification systems.
\item Invariance (Section~\ref{sec:invariance}): proof length does not depend on the encoding, and depends on the proof calculus only through the conversion relation. Copying conventions are not canonical, but conventions with a computable time bound never collapse (Theorem~\ref{thm:nocollapsebounded}), and a feasible proof length defined by a universal polynomial-time decoder is invariant up to an additive constant and lies below every feasible convention (Theorem~\ref{thm:invariance}).
\item The interest of a lemma can be defined from the gains it produces in proof length, and a lemma saves at most the length of its own proof (Proposition~\ref{prop:gain}).
\end{enumerate}

In short, the untyped metric measures the cost of \emph{describing} why two programs agree, the typed metric the cost of \emph{giving} the reason.

\subsection{Status}

This is a preliminary version, and some results are incomplete. Results are labelled as follows. A \emph{theorem}, \emph{proposition}, \emph{lemma} or \emph{corollary} has a complete proof here, which has not been independently checked. A \emph{claim} has a proof sketch whose details remain to be verified. A \emph{conjecture} is unproved. The main dependencies are summarised in Table~\ref{tab:status}.

\begin{table}[ht]
\centering
\small
\begin{tabular}{@{}>{\raggedright\arraybackslash}p{6.3cm}>{\raggedright\arraybackslash}p{2.1cm}>{\raggedright\arraybackslash}p{5.8cm}@{}}
\toprule
result & status & depends on\\
\midrule
proof length and depth (Thms.~\ref{thm:sum}, \ref{thm:depth}) & proved & --\\
no collapse, padding free (Thm.~\ref{thm:nocollapse}, Prop.~\ref{prop:padding}) & proved & --\\
collapse trilemma, cut inequality (Thm.~\ref{thm:trilemma}, Prop.~\ref{prop:cutL}) & proved & --\\
comparison and strictness (Thms.~\ref{thm:compare}, \ref{thm:strict}) & proved & the walking lemma of \cite{D}\\
common definition; justifications replace interpreters (Thm.~\ref{thm:justreplace}, Prop.~\ref{prop:condtrivial}) & proved & the walking lemma and symmetry corollary of \cite{D}\\
invariance of feasible proof length (Thms.~\ref{thm:nocollapsebounded}, \ref{thm:invariance}) & proved & time-bounded universal machines \cite{LV}\\
invariance across calculi; feasible distances (Claims~\ref{claim:calculus}, \ref{claim:feasiblecarry}) & sketch & --\\
lower bound for $d_{\max}$ without node charges & open & normalisation blow-up (Remark~\ref{rem:blowup})\\
plugging lemma (Lemma~\ref{lem:plug}) & sketch & --\\
oracle theorem (Thm.~\ref{thm:oracle}) & proved & junk lower bound (Conj.~\ref{conj:junk})\\
speed-up, self-listing functions (Claims~\ref{claim:speedup}, \ref{claim:selflist}) & sketch & speed-up theorems; a diagonal construction\\
\bottomrule
\end{tabular}
\caption{Status of the main results.}\label{tab:status}
\end{table}

\section{Preliminaries}\label{sec:prelim}

\subsection{Admissible type theories}

\begin{definition}\label{def:admissible}
A type theory $\TT$ is \emph{admissible} if it has the following features.
\begin{enumerate}[label=(A\arabic*)]
\item A base type $\N$ with $0$ and successor $\Sc$, function types, and recursors $\R$ at least at the types $\N$ and $\N\to\N$, with the reductions $\R\,0\,a\,f\to a$ and $\R\,(\Sc n)\,a\,f\to f\,n\,(\R\,n\,a\,f)$.
\item Strong normalisation and confluence for closed terms; the normal form $\nf(u)$ of a closed term $u$ is computable from $u$, and every closed term of type $\N$ normalises to a numeral.
\item Propositions, or types, expressing equations $u=v$ between terms of type $\N$, closed under universal quantification over $\N$ and over $\N\to\N$, with induction on $\N$ and proof terms. Definitional equality is free: a proof of a statement is also a proof of every statement with the same normal form.
\item Consistency, and soundness for equations between closed terms of type $\N$.
\end{enumerate}
\end{definition}

\begin{example}\label{ex:theories}
(a) G\"odel's System $\T$ \cite{Godel58} for terms, with proofs in Heyting arithmetic in all finite types $\HA$ \cite{Troelstra}, presented with free conversion. (b) Martin-L\"of type theory with natural numbers and identity types, in which programs, interpreters and proofs are terms of one theory. (c) For $k\ge1$, the fragment $\T_k$ of System $\T$ with recursors up to type level $k$, with correspondingly restricted proofs.
\end{example}

We fix closed terms $\eqf$ with $\eqf\,m\,n=1$ if $m=n$ and $\eqf\,m\,n=0$ otherwise, and write $\ite{c}{a}{b}$ for $\R\,c\,b\,(\lambda n\,y.\,a)$. Terms and proofs are words over a fixed finite alphabet, numerals are written in binary, and $|u|$ is the length of $u$ in bits. We write $\lg n=\log_2(n+2)$.

\begin{convention}[Logarithmic precision]\label{conv:log}
Constants $c$ depend only on $\TT$ and on fixed encodings. For quantities that depend on objects of total size $N$, we write $a\lea b$ if $a\le c\,b+c\lg N+c$, and $a\eqa b$ if $a\lea b$ and $b\lea a$. In each statement, $N$ is the sum of the sizes of the programs, proofs and interpreters involved.
\end{convention}

\subsection{Programs, interpreters, steps}

\begin{definition}
A \emph{program} is a closed normal term of type $\N\to\N$. Programs $p,q$ are \emph{equal}, $p\cong q$, if $\nf(p\,\bar n)=\nf(q\,\bar n)$ for every numeral $\bar n$.
\end{definition}

\begin{definition}
An \emph{interpreter} is a closed term $t$ of type $(\N\to\N)\to(\N\to\N)$ such that $t\,g\cong g$ for every program $g$. A \emph{certified interpreter} is a pair $(t,\pi)$ where $\pi$ is a proof in $\TT$ of $\forall g\,\forall x\,(t\,g\,x=g\,x)$.
\end{definition}

\begin{definition}
A \emph{step} from $a$ to $b$ is an interpreter $t$ with $\nf(t\,a)=b$; $a$ is its \emph{source} and $b$ its \emph{target}. A \emph{zigzag} from $p$ to $q$ is a sequence of programs $p=c_0,c_1,\dots,c_k=q$ together with, for each $i$, a step from $c_{i-1}$ to $c_i$ or from $c_i$ to $c_{i-1}$.
\end{definition}

An interpreter can use its argument only by applying it; it cannot inspect the code of a program, although it can compute the program's values at fixed numerals. Interpreters, and certificates, are closed under composition.

\subsection{Conditional size}

\begin{definition}\label{def:condsize}
Let $x,y$ be terms, the \emph{context}. A \emph{description} relative to $(x,y)$ is a finite sequence of \emph{items} $e_1,\dots,e_k$. Each item has an \emph{expansion}, a term or proof, and the expansion of the description is that of $e_k$. Items are of two kinds.
\begin{enumerate}
\item An \emph{expression} is a word over the alphabet of $\TT$ extended by \emph{pointers}. A pointer consists of a \emph{target}, which is either one of the two context terms or an earlier item $e_{i-j}$, named by its \emph{offset} $j\ge1$, and a \emph{position} $\ell\ge0$ in the preorder enumeration of the nodes of the target (of its expansion, if the target is an item). It stands for the subterm of the target at that position. The expansion of an expression replaces every pointer by the subterm it stands for.
\item A \emph{block} consists of two pointers, which name terms $x',y'$, and a description $D'$ relative to $(x',y')$, itself built by this definition. The expansion of the block is that of $D'$. Inside $D'$, context pointers refer to $x',y'$ and offsets count items of $D'$.
\end{enumerate}
The \emph{size} of a description is the sum of: the number of bits of its ordinary symbols; for each pointer, $2+2\lg j+2\lg\ell$ bits, with $j=0$ for a context target (a self-delimiting code of the target and the position); and $c_0$ bits for each item, where $c_0$ is a fixed constant (delimiters). For a term or proof $u$, the \emph{conditional size} $\cs u{x,y}$ is the least size of a description relative to $(x,y)$ whose expansion is $u$; the \emph{unconditioned size} is $|u|$.
\end{definition}

The cost of a pointer depends only on how far back its target lies, counted in items, and where in the target it points. It does not depend on the size of the rest of the description. Descriptions copy and share syntax; they compute nothing and search for nothing. Clearly $\cs u{x,y}\le|u|+c$; a subterm at position $\ell$ of $x$ or $y$ costs $2\lg\ell+c$, so $\cs s{x,y}\lea0$ for every subterm $s$ of $x$ or $y$, and $\cs x{x,y},\cs y{x,y}\le c$.

\begin{remark}[Why pointer costs are local]\label{rem:local}
If a pointer were charged $2\lg M$ bits, with $M$ the size of the whole description, then appending a long proof to a short one would raise the price of every pointer in the short one, and combining descriptions would cost more than a constant factor and $c\lg N$. With local costs, a description can be moved into a larger one without change: a contiguous run of items keeps its offsets, and a block re-binds the context. This is what the following lemma records.
\end{remark}

\begin{lemma}[Composition of descriptions]\label{lem:compose}
Let $E=e_1,\dots,e_k$ be a description relative to $(x,y)$.
\begin{enumerate}
\item If $D$ is a description relative to $(x,y)$, then $E$ followed by the items of $D$ is a description relative to $(x,y)$, of size $|E|+|D|$, in which the items of $D$ have their original expansions.
\item If $D$ is a description relative to $(x',y')$, where each of $x',y'$ is $x$, $y$, or the expansion of an item $e_i$, then $E$ followed by a block with context $(x',y')$ and body $D$ is a description relative to $(x,y)$ whose last item expands to the expansion of $D$, of size at most $|E|+|D|+2\lg(k-i_1+1)+2\lg(k-i_2+1)+c$, where $e_{i_1},e_{i_2}$ are the items named, if any.
\end{enumerate}
In particular, for terms $a,b,u$,
\[
\cs u{x,y}\le\cs u{a,b}+\cs a{x,y}+\cs b{x,y}+c,
\]
with the term $\cs a{x,y}$ omitted if $a\in\{x,y\}$, and likewise for $b$.
\end{lemma}

\begin{proof}
(1) Offsets inside $D$ count backwards within $D$, and context pointers of $D$ refer to $(x,y)$ in both places, so every pointer of $D$ names the same subterm and costs the same. (2) The two context pointers of the block cost as stated, and the body is unchanged. For the inequality, write an optimal description of $a$, then one of $b$, each in its own block with context $(x,y)$ so that its offsets are unaffected, and then a block with context (the two preceding items) and body an optimal description of $u$ relative to $(a,b)$; the offsets of the context pointers are $1$ and $2$.
\end{proof}

\begin{definition}
$L_{\TT}(p,q)$ is the least conditional size $\cs\sigma{p,q}$ of a proof $\sigma$ in $\TT$ of $\forall x\,(p\,x=q\,x)$, and $\infty$ if there is none. More generally, for programs $a,b$ we write $L^{p,q}_{\TT}(a,b)$ for the least size, relative to $(p,q)$, of a proof of $a\cong b$.
\end{definition}

\subsection{Distances}

\begin{definition}\label{def:distances}
Let $p\cong q$. The cost of a certified step $(t,\pi)$ \emph{relative to $(p,q)$} is $\cs{(t,\pi)}{p,q}$; for an uncertified step it is $\cs t{p,q}$. Each of the following is an infimum over zigzags from $p$ to $q$:
\begin{itemize}
\item $d_{\max}(p,q)$: the maximum of the costs of the steps;
\item $d_{\mathrm{sum}}(p,q)$: the sum of the costs of the steps plus $\sum\cs c{p,q}$ over the programs $c$ of the zigzag other than $p$ and $q$;
\item $d^{\mathrm{node}}_{\max}(p,q)$: the maximum, over the steps, of the cost of the step plus the conditional sizes of its source and target.
\end{itemize}
The \emph{unconditioned} distances $\bar d_{\max}$, $\bar d_{\mathrm{sum}}$, $\bar d^{\mathrm{node}}_{\max}$ are defined in the same way with unconditioned sizes. We write $d^{\TT}$ when the theory must be indicated, and state whether interpreters are certified; by default they are.
\end{definition}

All these functions are symmetric and vanish on the diagonal. The conditioned ones are bounded by the unconditioned ones up to $c$.

\begin{remark}[The identity-type reading]\label{rem:hott}
In homotopy type theory \cite{HoTT}, a path from $p$ to $q$ is an inhabitant of the identity type $p=q$, whose type contains the endpoints. The natural cost of an inhabitant is its size with its type given; a certified zigzag is in effect such an inhabitant. This accounts for both features of Definition~\ref{def:distances}: the endpoints are free, being part of the type, while intermediate programs must be paid for, since a composite path $p=r=q$ is an inhabitant of $p=q$, whose type does not mention $r$.
\end{remark}

\begin{remark}[Why copying and not computation]\label{rem:search}
If costs were conditional Kolmogorov complexities $C(\cdot\mid p,q)$, a proof of $p\cong q$ could be found from $p$ and $q$ by search, every provable equality would have a certificate of complexity $O(1)$, and all provably equal programs would be at bounded distance. More generally, the statement may contribute anything obtainable without search: copying, as in Definition~\ref{def:condsize}, or a limited inference procedure, as proof assistants use for implicit arguments. The results below hold, with the corresponding definition of $L_{\TT}$, for every such convention. Different conventions can change distances by more than a constant, but not the qualitative picture. Section~\ref{sec:invariance} shows that any convention with a computable time bound avoids collapse, and that a universal polynomial-time convention gives a version of $L_{\TT}$ that is invariant in the sense of time-bounded Kolmogorov complexity.
\end{remark}

\section{Basic properties}\label{sec:basic}

\subsection{Upper bounds and padding}

\begin{theorem}\label{thm:zigzag}
Let $p\cong q$. There are interpreters $t_1,t_2$ and a program $r$ with $\nf(t_1\,p)=\nf(t_2\,q)=r$, such that $\cs{t_1}{p,q},\cs{t_2}{p,q},\cs r{p,q}\lea0$. If $\sigma$ is a proof of $p\cong q$, then $t_1,t_2$ have certificates $\pi_1,\pi_2$ with $\cs{\pi_1}{p,q}\lea0$ and $\cs{\pi_2}{p,q}\lea\cs\sigma{p,q}$. Consequently $d_{\max}(p,q),d_{\mathrm{sum}}(p,q)\lea L_{\TT}(p,q)$, and for uncertified interpreters $d_{\max}(p,q)\lea0$.
\end{theorem}

\begin{proof}
Let
\begin{align*}
t_1&=\lambda g.\lambda x.\ \ite{\eqf(q\,x)(q\,x)}{g\,x}{q\,x},\\
t_2&=\lambda g.\lambda x.\ \ite{\eqf(g\,x)(q\,x)}{p\,x}{g\,x}.
\end{align*}
Relative to $(p,q)$ the occurrences of $p$ and $q$ are pointers. For every $n$, $\eqf(q\,\bar n)(q\,\bar n)=1$, so $t_1\,g\,\bar n=g\,\bar n$; the certificate $\pi_1$ instantiates the lemma $\forall m\,(\eqf\,m\,m=1)$, proved once by induction, at $q\,x$. For $t_2$, if $g\,\bar n=q\,\bar n$ the output is $p\,\bar n=q\,\bar n=g\,\bar n$, and otherwise it is $g\,\bar n$; the certificate $\pi_2$ is a case distinction that uses $\sigma$. Finally
\[
t_1\,p\ \to_\beta\ \lambda x.\ \ite{\eqf(q\,x)(q\,x)}{p\,x}{q\,x}\ \leftarrow_\beta\ t_2\,q,
\]
and this common term, which is built from $p$, $q$ and constantly many symbols, is the program $r$, up to normalisation of the subterms $p\,x$ and $q\,x$, which are copies of the bodies of $p$ and $q$.
\end{proof}

So zigzag classes are exactly the classes of $\cong$, and, for certified interpreters, the classes of equality provable in $\TT$. Without certificates the conditioned distance is trivial; the content lies in the certificates.

\begin{proposition}[Padding is free]\label{prop:padding}
Let $p=\lambda x.\,B$ be a program, $J$ any closed term of type $\N\to\N$, and $p_J=\lambda x.\,\ite{\eqf(J\,x)(J\,x)}{B}{0}$. Then $d_{\max}(p,p_J)\lea0$ and $d_{\mathrm{sum}}(p,p_J)\lea0$.
\end{proposition}

\begin{proof}
The interpreter $\lambda g.\lambda x.\,\ite{\eqf(J\,x)(J\,x)}{g\,x}{0}$ maps $p$ to $p_J$. Relative to $(p,p_J)$, $J$ is a pointer into $p_J$, and the certificate instantiates $\forall m\,(\eqf\,m\,m=1)$ at a pointer.
\end{proof}

The same holds for any rewrite whose harmlessness follows from a fixed lemma instantiated at material present in the two programs. A rewrite such as $\ite{\eqf(J_1\,x)(J_2\,x)}{B}{0}$ with different but provably equal $J_1,J_2$ is charged for a proof that $J_1\cong J_2$. Triviality is derived, not stipulated: a rewrite is trivial when little information beyond the two programs is needed to justify it.

\subsection{Proof extraction}

\begin{lemma}[Proof extraction]\label{lem:extract}
Let a zigzag of certified steps lead from $p$ to $q$, with step costs $k_1,\dots,k_m$ relative to $(p,q)$, and let $S$ be the set of programs of the zigzag that are sources of steps. Then $L_{\TT}(p,q)\le c\bigl(\sum_ik_i+\sum_{a\in S}\cs a{p,q}\bigr)+c$.
\end{lemma}

\begin{proof}
For a step $(t,\pi)$ from $a$ to $b$, instantiate $\pi$ at $g:=a$, giving $\forall x\,(t\,a\,x=a\,x)$; since $\nf(t\,a)=b$ and conversion is free, this is a proof of $a\cong b$ in which $b$ is not written. Two steps from $a$ and from $b$ with a common target $r$ give $t\,a\cong a$ and $t'\,b\cong b$ with $t\,a$ and $t'\,b$ convertible, hence $a\cong b$ without writing $r$. Combine these proofs by symmetry and transitivity.

It remains to bound the size of the combined description relative to $(p,q)$; here the locality of pointer costs (Remark~\ref{rem:local}) is used. Go along the zigzag and, for each segment consisting of one step, or of two steps with a common target, append the following items: for each source $a$ of the segment, a block with context $(p,q)$ and body an optimal description of $a$; for each step, a block with context $(p,q)$ and body an optimal description of $(t,\pi)$; an expression instantiating each $\pi$ at its source; if the segment has two steps, an expression combining the two instances; and an expression applying transitivity to the item that concluded the previous segment and the item that concludes this one. A segment has at most eight items, so every offset is at most $9$ and every pointer used in the new expressions points at a root, at cost $c$. By Lemma~\ref{lem:compose}(1), the blocks keep their sizes. The segment therefore costs at most its step costs, the sizes of its sources, and a constant. Since every step cost is at least $c_0\ge1$, the constants sum to at most $c\sum_ik_i$.
\end{proof}

\subsection{Proof length and depth}

\begin{theorem}[Additive distance is proof length]\label{thm:sum}
For certified interpreters, $d_{\mathrm{sum}}(p,q)\eqa L_{\TT}(p,q)$.
\end{theorem}

\begin{proof}
$L_{\TT}\lea d_{\mathrm{sum}}$ by Lemma~\ref{lem:extract}, since $d_{\mathrm{sum}}$ charges the conditional size of every program of the zigzag other than $p$ and $q$, and $p,q$ cost $\lea0$. $d_{\mathrm{sum}}\lea L_{\TT}$ by Theorem~\ref{thm:zigzag}.
\end{proof}

\begin{definition}
The \emph{depth} of the equality of $p$ and $q$ is
\[
D_{\TT}(p,q)=\min_{p=a_0,\dots,a_k=q}\ \max_{1\le i\le k}\Bigl(L^{p,q}_{\TT}(a_{i-1},a_i)+\cs{a_{i-1}}{p,q}+\cs{a_i}{p,q}\Bigr),
\]
the minimum over decompositions of a proof of $p\cong q$ through intermediate programs of the cost of the hardest step.
\end{definition}

\begin{theorem}[Ultrametric distance with node charges is depth]\label{thm:depth}
For certified interpreters, $d^{\mathrm{node}}_{\max}(p,q)\eqa D_{\TT}(p,q)$.
\end{theorem}

\begin{proof}
For $\lea$, take an optimal decomposition $p=a_0,\dots,a_k=q$ and apply the construction of Theorem~\ref{thm:zigzag} to each pair $(a_{i-1},a_i)$, with all descriptions relative to $(p,q)$. The occurrences of $a_{i-1}$ and $a_i$ in $t_1,t_2$ and in the middle program are written as blocks with context $(p,q)$, at cost $\cs{a_{i-1}}{p,q}+\cs{a_i}{p,q}+c$, and the certificate of $t_2$ uses a proof witnessing $L^{p,q}_{\TT}(a_{i-1},a_i)$. Each of the two steps then has node cost $\lea L^{p,q}_{\TT}(a_{i-1},a_i)+\cs{a_{i-1}}{p,q}+\cs{a_i}{p,q}$. For $\mathrel{\ge^+}$, in a zigzag of maximal node cost $m$ every program has conditional size at most $m$, and Lemma~\ref{lem:extract}, applied to each step or to each pair of steps with a common target, gives proofs of size $\lea m$ between consecutive sources.
\end{proof}

\begin{remark}[The lower bound without node charges]\label{rem:blowup}
For $d_{\max}$ without node charges, the inequality $D_{\TT}\lea d_{\max}$, or any lower bound in terms of $L_{\TT}$, is open. The interpreter
\[\lambda g.\lambda x.\,\ite{\eqf(g\,x)(g\,x)}{g\,x}{g\,x}\]
has constant size and doubles the number of copies of its argument, so $k$ applications produce programs $2^k$ times larger at constant cost, and Lemma~\ref{lem:extract} then yields proofs dominated by the sizes of intermediate programs. Interpreters that use their argument at most once (affine interpreters) cannot cause this blow-up.
\end{remark}

\subsection{No collapse}

\begin{theorem}\label{thm:nocollapse}
For certified interpreters, $d_{\mathrm{sum}}(p,q)$ is not bounded by any computable function of $|p|+|q|$ on pairs of programs that are provably equal in $\TT$.
\end{theorem}

\begin{proof}
By Theorem~\ref{thm:sum} it suffices to show this for $L_{\TT}$. If $L_{\TT}(p,q)\le f(|p|+|q|)$ for all provably equal pairs and a computable $f$, provable equality would be decidable, by checking the finitely many descriptions of size at most $f(|p|+|q|)$. It is not. Every $\Pi^0_1$ sentence is provably equivalent, with overhead linear in its length, to an equation $\lambda x.\,0\cong\lambda x.\,\chi(x)$ with $\chi$ primitive recursive and hence definable in $\TT$. The $\Sigma^0_1$ sentences refutable in a consistent theory containing arithmetic form a set recursively inseparable from the true ones \cite{Rogers}, so the provable $\Pi^0_1$ sentences form an undecidable set.
\end{proof}

\subsection{Directedness}

\begin{example}\label{ex:directed}
Let $p=\lambda x.\,x$ and $q=\lambda x.\,\R\,x\,0\,(\lambda n\,y.\,\Sc y)$. The interpreter
\[\lambda g.\lambda x.\,\R\,(g\,x)\,0\,(\lambda n\,y.\,\Sc y)\]
is provably the identity and maps $p$ to $q$. A step from $q$ to $p$ would have to remove a recursor stuck on the variable $x$.
\end{example}

\begin{conjecture}[Core conjecture]\label{conj:core}
For every interpreter $t$ and program $p$, $\nf(t\,p)$ contains an instance of the stuck part of $\nf(p\,x)$.
\end{conjecture}

Under Conjecture~\ref{conj:core}, steps in one direction alone cannot link programs with unrelated stuck parts, which is why distances are defined with zigzags.

\section{The collapse trilemma and cut metrics}\label{sec:trilemma}

\subsection{The trilemma}

In this section $\rho$ is any symmetric function on pairs of equal programs, in any of the settings of this paper or of \cite{D}, and $T$ is a sound theory.

\begin{definition}
Let $\varepsilon\ge0$. We say that $\rho$ has
\begin{itemize}
\item \emph{$\varepsilon$-cheap padding} if for every program $x$ and word $w$ there is a program $x\oplus w\cong x$ from which $w$ is computable, with $\rho(x,x\oplus w)\le\varepsilon$;
\item \emph{$\varepsilon$-cheap checking} if $\rho(x\oplus\sigma,j)\le\varepsilon$ whenever $\sigma$ is a proof in $T$ that $x\cong j$.
\end{itemize}
\end{definition}

\begin{theorem}[Collapse trilemma]\label{thm:trilemma}
Suppose $\rho$ has $\varepsilon$-cheap padding and $\varepsilon$-cheap checking, and $\rho(x,z)\le F\bigl(\rho(x,y),\rho(y,z)\bigr)+\delta(y;x,z)$ for all $x,y,z$, a nondecreasing function $F$ and some $\delta\ge0$. Then
\[
\rho(x,j)\le F(\varepsilon,\varepsilon)+\delta(x\oplus\sigma;x,j)
\]
whenever $\sigma$ is a proof in $T$ that $x\cong j$. In particular, if $\delta=0$, all $T$-provably equal programs are within distance $F(\varepsilon,\varepsilon)$; this applies to the ultrametric inequality, to the triangle inequality, and to every relaxed triangle inequality $\rho(x,z)\le K(\rho(x,y)+\rho(y,z))$.
\end{theorem}

\begin{proof}
Take $y=x\oplus\sigma$.
\end{proof}

So a distance with cheap padding and without collapse must either make checking expensive or have an error term $\delta$ depending on the intermediate point itself. Table~\ref{tab:trilemma} places the versions considered.

\begin{table}[ht]
\centering\small
\begin{tabular}{@{}>{\raggedright\arraybackslash}p{3.3cm}>{\raggedright\arraybackslash}p{2.4cm}>{\raggedright\arraybackslash}p{2.2cm}>{\raggedright\arraybackslash}p{2.6cm}>{\raggedright\arraybackslash}p{3.4cm}@{}}
\toprule
version & inequality & padding & checking & result\\
\midrule
untyped \cite{D} & ultrametric & constant & constant & bounded on provable pairs\\
time-charged untyped & ultrametric & logarithmic & logarithmic & logarithmic in proof length\\
certified untyped & ultrametric & constant & fails for $T$ & collapse for weaker theories\\
typed, unconditioned & ultrametric & not cheap & not cheap & no collapse; padding costly\\
typed, conditioned & cut inequality & logarithmic & fails under copying & no collapse; padding free\\
\bottomrule
\end{tabular}
\caption{The versions of the metric and the trilemma.}\label{tab:trilemma}
\end{table}

\begin{proposition}\label{prop:untypedtri}
The untyped metric of \cite{D} has $c$-cheap padding and $c$-cheap checking for every sound recursively axiomatised theory $T$.
\end{proposition}

\begin{proof}
Padding: the walking lemma of \cite{D}, applied to the relation generated by the pairs $(x,\mathrm{pad}(x,w))$. Checking: the interpreter that reads the padding of its input, tests whether it is a proof in $T$ that its program equals some $j$, outputs $j$ if so and acts as the identity otherwise; it is an interpreter because $T$ is sound, and its complexity is constant.
\end{proof}

\begin{claim}[Time-charged untyped metric]\label{claim:kt}
Charge each step $x\mapsto s(x)$ of the untyped metric by $K(s)$ plus the logarithm of the running time of $s$ on $x$, in the manner of Levin's complexity $Kt$ \cite{LV}. Then padding and checking are cheap up to logarithmic terms, and provably equal programs $p,q$ are at distance $O(\lg(L+|p|+|q|))$, where $L$ is the length of a proof of their equality.
\end{claim}

\begin{proof}[Sketch]
A proof can be written into a program as padding by a long chain of counter steps, each running in time polynomial in the size of the program, and then checked in polynomial time. Writing a proof costs no more than writing junk.
\end{proof}

\subsection{Cut metrics}

\begin{definition}\label{def:cutmetric}
A symmetric function $\rho$ on pairs of equal programs with $\rho(x,x)=0$ is a \emph{cut metric} if, for all $x\cong y\cong z$,
\[
\rho(x,z)\le c\bigl(\rho(x,y)+\rho(y,z)+\cs y{x,z}\bigr)+c\lg N,
\]
and a \emph{cut ultrametric} if
\[
\rho(x,z)\le\max\bigl(\rho(x,y),\rho(y,z)\bigr)+c\,\cs y{x,z}+c,
\]
with factor $1$ in front of the maximum.
\end{definition}

\begin{proposition}[Cut rule]\label{prop:cutL}
$L_{\TT}(p,r)\le L_{\TT}(p,q)+L_{\TT}(q,r)+\cs q{p,r}+c$.
\end{proposition}

\begin{proof}
Let $D_1,D_2$ be optimal descriptions of proofs $\sigma_1$ of $p\cong q$ relative to $(p,q)$ and $\sigma_2$ of $q\cong r$ relative to $(q,r)$, and $D_q$ an optimal description of $q$ relative to $(p,r)$. Relative to $(p,r)$, write: a block with context $(p,r)$ and body $D_q$; a block with context ($p$, the previous item) and body $D_1$; a block with context (the item two back, $r$) and body $D_2$; and the expression applying transitivity to the two previous items. The proofs $\sigma_1,\sigma_2$ appear verbatim, re-bound to the new context, so no pointer inside them changes. All offsets are at most $2$, so by Lemma~\ref{lem:compose} the size is at most $|D_q|+|D_1|+|D_2|+c$. The intermediate statement $q$ is written exactly once, in $D_q$.
\end{proof}

\begin{corollary}\label{cor:cut}
$d_{\mathrm{sum}}$ is a cut metric, and $d_{\max}$ and $d^{\mathrm{node}}_{\max}$ are cut ultrametrics.
\end{corollary}

\begin{proof}
For $d_{\mathrm{sum}}$, combine Theorem~\ref{thm:sum} with Proposition~\ref{prop:cutL}; the constant factor of the cut-metric inequality comes from Theorem~\ref{thm:sum}. For $d_{\max}$ and $d^{\mathrm{node}}_{\max}$, concatenate optimal zigzags from $p$ to $q$ and from $q$ to $r$. By the inequality of Lemma~\ref{lem:compose}, with $(a,b)=(p,q)$ or $(q,r)$, every term or proof described relative to $(p,q)$ or $(q,r)$ has a description relative to $(p,r)$ larger by at most $\cs q{p,r}+c$. This raises the cost of each step by at most $\cs q{p,r}+c$, and its node cost, which involves three conditional sizes, by at most $3\cs q{p,r}+3c$.

The same argument does not give the cut inequality of $d_{\mathrm{sum}}$ directly: re-rooting each step separately would charge $\cs q{p,r}$ once per step. Theorem~\ref{thm:sum} avoids this by passing to a single proof, in which $q$ is written once.
\end{proof}

The cut inequality is the mildest error term compatible with Theorem~\ref{thm:trilemma}: it charges the information in the intermediate point that the endpoints do not supply. Three observations show that it is the correct shape for a distance built on proofs.

\emph{The cut rule.} Proofs of $A=B$ and $B=C$ yield a proof of $A=C$, but the cut formula $B$ must be stated; proof length satisfies the triangle inequality only up to the size of the cut formula \cite{Pudlak}. By Theorem~\ref{thm:sum}, the cut inequality of $d_{\mathrm{sum}}$ is this rule seen through the metric.

\emph{Implicit arguments.} Path composition takes $\alpha:x=y$ and $\beta:y=z$ to $\alpha\cdot\beta:x=z$. In $\alpha$ and $\beta$ the point $y$ appears in the types; in the composite it has left the type and must be determined by the term. The cut term is the cost of making this implicit argument explicit (Remark~\ref{rem:hott}).

\emph{The chain rule.} As $K(x,y)=K(x)+K(y\mid x)+O(\log)$ charges for a second object given the first, a route via $y$ costs what it takes to specify $y$ given the endpoints. Information distance \cite{BGLVZ} satisfies an ordinary triangle inequality up to logarithmic terms because padding is not cheap for it.

\begin{remark}[Why the untyped metric is exact]
In \cite{D} a step is justified by a recursively enumerable relation, paid for by a description of a generator, which covers every step it justifies without restating anything. In the typed setting a step is justified by a proof, and the proof of a composite equation must restate its intermediate statement. The exactness of the untyped metric is of a piece with its collapse.
\end{remark}

\begin{claim}[Exactness requires separating programs from proofs]\label{claim:exact}
Charging each step relative to its own source and target gives an exact ultrametric with cheap padding. By Theorem~\ref{thm:trilemma} it avoids collapse only if checking is not cheap, that is, only if a proof cannot be copied out of a program. This holds when programs and proofs have separate syntax, as for System $\T$ with $\HA$, and fails in theories, such as Martin-L\"of type theory, in which a program can contain a proof term as a stuck subterm, for instance a transport along a proof depending on the input variable.
\end{claim}

\begin{remark}[Structural consequences]\label{rem:structure}
In an ultrametric each level $\{(x,y):\rho(x,y)\le n\}$ is an equivalence relation. Results that rest on this, such as the self-similarity of the levels of the untyped metric and the topos-theoretic picture in which the metric is a filtration of extensional equality \cite{Topos}, have no direct analogue for cut ultrametrics. The levels cannot be made transitive: the equivalence relation generated by a level permits free chaining through intermediate programs, which by Theorem~\ref{thm:trilemma} recreates the collapse. The natural replacement is an equality graded by cost, with composition charged for the intermediate point.
\end{remark}

\section{Invariance}\label{sec:invariance}

Kolmogorov complexity owes its canonical status to the invariance theorem: an optimal description method exists, and changing the method changes complexity by at most an additive constant \cite{LV}. This section asks how far $L_{\TT}$ has a similar property. There are four sources of variation: the encoding of terms and proofs, the proof calculus that presents $\TT$, the convention for what the endpoints supply, and the theory $\TT$ itself. The last is a parameter, compared across theories by simulations (Section~\ref{sec:theories}), and is not a failure of invariance. We treat the other three.

\subsection{Encodings and calculi}

\begin{proposition}[Encodings]\label{prop:encoding}
Let two encodings of the symbols of $\TT$ be given, each assigning a fixed binary codeword to every symbol, and let $L,L'$ be the corresponding proof lengths. Then $L'\le c\,L+c$.
\end{proposition}

\begin{proof}
Translate a description symbol by symbol. Pointer costs are unchanged, since positions count nodes, not bits, and offsets count items. Ordinary symbols change in size by at most the ratio of the longest to the shortest codeword.
\end{proof}

\begin{claim}[Calculi]\label{claim:calculus}
Let two proof calculi for $\TT$ have the same terms, the same formulas and the same conversion relation, and suppose each rule of either calculus is derivable in the other by a fixed derivation scheme. Then the corresponding proof lengths agree up to $\eqa$.
\end{claim}

\begin{proof}[Sketch]
Replace each rule application by an instance of its scheme. The instance has a fixed number of lines, each built from the premises and conclusion of the original rule by a fixed context; with the premises written once as items and referred to by pointers at offset $O(1)$, its description has size at most a constant times that of the rule application. This is the argument of Cook and Reckhow for Frege systems \cite{CookReckhow}, with sharing in place of line counting.
\end{proof}

The hypothesis that the conversion relation is the same cannot be dropped. Whether a computation is absorbed into conversion can change the lengths of proofs by more than any elementary function, as in deduction modulo and the Poincar\'e principle (Section~\ref{sec:interest}). The conversion relation is therefore part of $\TT$, not of its presentation.

\subsection{Conventions}

\begin{definition}\label{def:convention}
A \emph{convention} is a partial computable function $\Phi$ which, given a word $w$ and terms $x,y$, outputs a description relative to $(x,y)$ in the sense of Definition~\ref{def:condsize}. It \emph{runs in time} $t$ if $\Phi(w,x,y)$ is computed within $t(n)$ steps, $n=|w|+|x|+|y|$. The proof length under $\Phi$ is
\[
L^{\Phi}_{\TT}(p,q)=\min\{|w|:\ \text{the expansion of }\Phi(w,p,q)\text{ is a proof of }p\cong q\text{ in }\TT\}.
\]
The convention of Definition~\ref{def:condsize} is the \emph{copying convention} $\Phi_{\mathrm{id}}(w,x,y)=w$, which runs in linear time; $L^{\Phi_{\mathrm{id}}}_{\TT}=L_{\TT}$ up to the coding of descriptions as words.
\end{definition}

A convention is a decoder: it may copy from the endpoints, infer implicit arguments, run a decision procedure, or search. The convention matters, because one that searches without bound collapses the metric (Remark~\ref{rem:search}).

\begin{remark}[No invariance among copying conventions]\label{rem:nocopyinv}
The invariance theorem rests on a universal machine that reads a description of another machine and simulates it. Simulation is computation. A class of conventions that only copy therefore has no evident universal member: the copying convention of Definition~\ref{def:condsize} is one natural choice among several, such as conventions that copy only from the endpoints, or that copy arbitrary contiguous pieces of earlier output in the manner of Lempel--Ziv. For strings, the corresponding grammar-based and Lempel--Ziv compressors differ by factors of logarithmic order on suitable inputs \cite{Rytter,Charikar}, and we expect similar gaps between copying conventions for terms. These exceed the precision of $\eqa$. We do not make the class of copying conventions precise.
\end{remark}

The following observation shows that the line that matters for collapse is not between copying and computing but between bounded and unbounded search.

\begin{theorem}[No collapse for bounded conventions]\label{thm:nocollapsebounded}
Let $\Phi$ be a convention that runs in time $t$ for a computable $t$. Then $L^{\Phi}_{\TT}(p,q)$ is not bounded by any computable function of $|p|+|q|$ on pairs of programs that are provably equal in $\TT$.
\end{theorem}

\begin{proof}
If $L^{\Phi}_{\TT}(p,q)\le f(|p|+|q|)$ on provably equal pairs, with $f$ computable, then $p\cong q$ is provable if and only if for some $w$ with $|w|\le f(|p|+|q|)$ the computation of $\Phi(w,p,q)$ halts within $t(|w|+|p|+|q|)$ steps with a description whose expansion is a proof of $p\cong q$. Expansions are computable and proofs are decidable, so this is decidable, contradicting the proof of Theorem~\ref{thm:nocollapse}.
\end{proof}

\begin{definition}\label{def:feasible}
Fix a universal machine $U$ with prefix-free programs and an integer $k\ge2$. The \emph{feasible proof length of degree $k$} is
\[
\begin{aligned}
L^{(k)}_{\TT}(p,q)=\min\{|w|:\ &U(w,p,q)\text{ halts within }n^k\text{ steps}\\&\text{and its output expands to a proof of }p\cong q\},
\end{aligned}
\]
where $n=|w|+|p|+|q|$.
\end{definition}

\begin{theorem}[Invariance]\label{thm:invariance}
For every convention $\Phi$ that runs in time $O(n^{k-1})$ there is a constant $c_\Phi$ with
\[
L^{(k)}_{\TT}(p,q)\le L^{\Phi}_{\TT}(p,q)+c_\Phi
\]
for all $p,q$. In particular $L^{(k)}_{\TT}\le L_{\TT}+c$, and $L^{(k)}_{\TT}$ is minimal, up to an additive constant, among the proof lengths given by conventions of time $O(n^{k-1})$.
\end{theorem}

\begin{proof}
Let $u$ be a prefix-free program for $\Phi$. On input $uw$, the universal machine simulates $\Phi$ on $(w,p,q)$ with overhead $O(m\log m)$ for $m=O(n^{k-1})$ steps \cite{LV}, which is at most $n^k$ for large $n$; finitely many small inputs are absorbed into $c_\Phi$. The copying convention runs in linear time, which is $O(n^{k-1})$ for every $k\ge2$.
\end{proof}

Thus $L^{(k)}_{\TT}$ is canonical in the sense of time-bounded Kolmogorov complexity: it is independent, up to an additive constant, of the machine model and of every feasible convention of lower degree. It lies below every such convention, and in particular below copying, conventions of limited inference, and any fixed polynomial-time decision procedure. By Theorem~\ref{thm:nocollapsebounded} it does not collapse.

\begin{claim}\label{claim:feasiblecarry}
The results of Sections~\ref{sec:basic} and~\ref{sec:trilemma} hold for $L^{(k)}_{\TT}$ and for the distances defined with feasible conventions of degree $k$ in place of conditional size, with the degree increased by at most one where descriptions are combined.
\end{claim}

\begin{proof}[Sketch]
Combining descriptions, as in Lemma~\ref{lem:compose} and in the proofs of Lemma~\ref{lem:extract} and Proposition~\ref{prop:cutL}, becomes running several decoders one after another and assembling their outputs. The programs are concatenated with self-delimiting codes, and their running times add. The number of decoders combined is at most the length of the zigzag, which is bounded by the total size, so the total time stays polynomial.
\end{proof}

\subsection{What remains}

\emph{The degree.} Different degrees can give different values. A proof may contain a component that can be computed from the statement in time $n^{k+1}$ but has no short description computable in time $n^k$, by the time hierarchy theorem. As for time-bounded Kolmogorov complexity, the degree is a parameter.

\emph{Search and checking.} A decoder of degree $k$ can search through all descriptions of size $a\lg n$ in polynomial time, so in this respect raising the degree only moves a threshold of order $\lg n$, which is below the precision of $\eqa$. But to use such a search the decoder must recognise a proof, and with free conversion, proof checking in $\TT$ is decidable but not feasible. Whether $L^{(k)}$ and $L^{(k+1)}$ agree up to $\eqa$ for theories in which checking is feasible, such as fragments with bounded conversion, is open.

\emph{Copying against computation.} The gap between $L_{\TT}$ and $L^{(k)}_{\TT}$ is large exactly when a proof contains long material that can be computed from the statement, such as an exhaustive case check or a satisfiability certificate. Under $L^{(k)}$, feasible verification is free and only the argument beyond it is charged. This matches the practice of proof assistants, which accept the outputs of certified decision procedures, and the view that exhaustive checking contributes length without contributing ideas. Which of the two quantities is the better measure of a justification is a question of interpretation; the results of this paper hold for both.

\section{Relation to the untyped metric}\label{sec:relation}

Fix a recursive injective coding $p\mapsto\code p$ of programs of $\TT$ into indices of the acceptable numbering of \cite{D}, with decidable range, such that $\phi_{\code p}$ is the function computed by $p$. We use the untyped metric of \cite{D} with zigzags; by the symmetry corollary of \cite{D} this changes it by at most an additive constant.

\begin{theorem}[Comparison]\label{thm:compare}
For every admissible $\TT$ and $p\cong q$,
\[
d(\code p,\code q)\le c\,\bar d_{\max}(p,q)+c,\qquad d(\code p,\code q)\le c\,d_{\max}(p,q)+c(|p|+|q|)+c,
\]
where $\bar d_{\max}$ and $d_{\max}$ are the uncertified typed distances.
\end{theorem}

\begin{proof}
For an interpreter $t$ let $s_t$ map $\code a$ to $\code{\nf(t\,a)}$ and fix every number outside the range of the coding. It is total since $\TT$ normalises, it is an interpreter in the sense of \cite{D} since $t\,a\cong a$, and $K(s_t)\le c|t|+c$. A forward step is an untyped step of comparable cost, and a backward step costs at most a constant more by symmetry. Apply the ultrametric inequality. For conditioned costs, a description relative to $(p,q)$ yields $t$ once $p,q$ are given, at extra cost $c(|p|+|q|)$.
\end{proof}

The map $t\mapsto s_t$ is the soundness map of realizability, which turns terms into realizers \cite{vanOosten}. In the terms of \cite{Topos}, the typed metrics live on the syntax of $\TT$, the untyped metric on realizers, and in the effective topos \cite{Hyland}, where each fibre becomes a single point, neither survives.

\begin{theorem}[Strictness]\label{thm:strict}
There is a constant $c_0$ such that for every computable $f$ there are programs $p,q$, provably equal in $\TT$, with $d(\code p,\code q)\le c_0$ and $d_{\mathrm{sum}}(p,q)>f(|p|+|q|)$.
\end{theorem}

\begin{proof}
Equality provable in $\TT$, transported by the coding, is a sound recursively enumerable relation, so the walking lemma of \cite{D} gives $d(\code p,\code q)\le c_0$. The second part is Theorem~\ref{thm:nocollapse}.
\end{proof}

Both metrics are instances of one definition, in which a step is justified and charged for its justification: in \cite{D} by a sound relation and the size of its generator, here by a proof and its length given its statement. The next section makes this precise.

\section{A common definition}\label{sec:common}

This section states one definition of which the untyped metric of \cite{D} and the typed distances of this paper are instances, and locates the differences between them in its parameters.

\subsection{Justification systems}

\begin{definition}\label{def:jsystem}
A \emph{justification system} $\mathcal J$ consists of
\begin{itemize}
\item a set of \emph{programs} with an equivalence relation $\cong$;
\item a set of \emph{justifications} with a relation $j\colon a\leadsto b$, read ``$j$ justifies a step from $a$ to $b$'', which is \emph{sound}: $j\colon a\leadsto b$ implies $a\cong b$;
\item a \emph{cost} $\kappa(j\mid x,y)\in\N$ for each justification $j$ and each pair $x\cong y$, the \emph{context}, and a \emph{node cost} $\kappa(a\mid x,y)\in\N$ for each program $a$.
\end{itemize}
\end{definition}

\begin{definition}\label{def:jdist}
Let $\mathcal J$ be a justification system and $p\cong q$. A \emph{zigzag} from $p$ to $q$ is a sequence $p=c_0,\dots,c_k=q$ with justifications $j_i$ such that $j_i\colon c_{i-1}\leadsto c_i$ or $j_i\colon c_i\leadsto c_{i-1}$. All costs are taken in the context $(p,q)$, and each of the following is an infimum over zigzags:
\begin{itemize}
\item $d^{\mathcal J}_{\max}(p,q)$: the maximum of $\kappa(j_i\mid p,q)$;
\item $d^{\mathcal J}_{\mathrm{sum}}(p,q)$: the sum of $\kappa(j_i\mid p,q)$ plus the sum of $\kappa(c_i\mid p,q)$ for $0<i<k$;
\item $d^{\mathcal J,\mathrm{node}}_{\max}(p,q)$: the maximum over $i$ of $\kappa(j_i\mid p,q)+\kappa(c_{i-1}\mid p,q)+\kappa(c_i\mid p,q)$.
\end{itemize}
\end{definition}

A cost that does not depend on the context is \emph{unconditioned}. The systems used in this paper and in \cite{D} are listed in Table~\ref{tab:systems}. In the untyped systems the programs are the indices of one fibre of the acceptable numbering of \cite{D}, and node costs are $0$; in the typed systems the programs are closed normal terms of type $\N\to\N$, and the node cost is the conditional size $\cs a{x,y}$, or the size $|a|$ for $\bar{\mathsf T}$.

\begin{table}[ht]
\centering\small
\begin{tabular}{@{}>{\raggedright\arraybackslash}p{1.1cm}>{\raggedright\arraybackslash}p{4.1cm}>{\raggedright\arraybackslash}p{3.6cm}>{\raggedright\arraybackslash}p{4.6cm}@{}}
\toprule
system & justifications & $j\colon a\leadsto b$ iff & cost $\kappa(j\mid x,y)$\\
\midrule
$\mathsf U$ & interpreters $s$ of \cite{D} & $s(a)=b$ & $K(s)$\\
$\mathsf U_{\mathrm R}$ & sound r.e.\ relations $R$ & $a\mathrel Rb$ & $K(R)$\\
$\mathsf U_{\mathrm c}$ & interpreters $s$ of \cite{D} & $s(a)=b$ & $K(s\mid x,y)$\\
$\mathsf T$ & certified interpreters $(t,\pi)$ & $\nf(t\,a)=b$ & $\cs{(t,\pi)}{x,y}$\\
$\mathsf T^-$ & interpreters $t$ & $\nf(t\,a)=b$ & $\cs t{x,y}$\\
$\bar{\mathsf T}$ & certified interpreters $(t,\pi)$ & $\nf(t\,a)=b$ & $|(t,\pi)|$\\
$\mathsf T_\pi$ & proofs $\sigma$ in $\TT$ & $\sigma$ proves $a\cong b$ & $\cs\sigma{x,y}$\\
$\mathsf T^{(k)}$ & certified interpreters $(t,\pi)$ & $\nf(t\,a)=b$ & feasible size of degree $k$ (Section~\ref{sec:invariance})\\
\bottomrule
\end{tabular}
\caption{Justification systems. $K$ is plain Kolmogorov complexity, and $K(s)$, $K(R)$ are the least complexities of indices.}\label{tab:systems}
\end{table}

\begin{proposition}\label{prop:instances}
\begin{enumerate}
\item On every fibre, $|d^{\mathsf U}_{\max}(i,j)-d(i,j)|\le c$, where $d$ is the metric of \cite{D}.
\item $d^{\mathsf T}_{\max}$, $d^{\mathsf T}_{\mathrm{sum}}$, $d^{\mathsf T,\mathrm{node}}_{\max}$ are the distances of Definition~\ref{def:distances}; $d^{\mathsf T^-}$ and $d^{\bar{\mathsf T}}$ are their uncertified and unconditioned variants.
\end{enumerate}
\end{proposition}

\begin{proof}
(1) The metric $d$ is defined with chains of forward steps. Zigzags allow backward steps, and by the symmetry corollary of \cite{D} a backward step of cost $m$ can be replaced by a forward chain of cost at most $m+c$; the ultrametric inequality then gives the claim. (2) By definition.
\end{proof}

\subsection{Interpreters and their justifications}

An interpreter is a device for applying a justification. In both settings, a step can always be replaced by its justification, and conversely, at small cost.

\begin{theorem}\label{thm:justreplace}
\begin{enumerate}
\item $|d^{\mathsf U}_{\max}-d^{\mathsf U_{\mathrm R}}_{\max}|\le c$.
\item $d^{\mathsf T}_{\mathrm{sum}}\eqa d^{\mathsf T_\pi}_{\mathrm{sum}}\eqa L_{\TT}$.
\item $d^{\mathsf T,\mathrm{node}}_{\max}\eqa d^{\mathsf T_\pi,\mathrm{node}}_{\max}=D_{\TT}$.
\end{enumerate}
\end{theorem}

\begin{proof}
(1) An interpreter $s$ generates a sound relation $R_s$ with $K(R_s)\le K(s)+c$, and $s(a)=b$ implies $a\mathrel{R_s}b$; so $d^{\mathsf U_{\mathrm R}}_{\max}\le d^{\mathsf U}_{\max}+c$. Conversely, if $a\mathrel Rb$ then $d(a,b)\le K(R)+c$ by the walking lemma of \cite{D}; combining the steps of a zigzag by the ultrametric inequality of $d$ and using Proposition~\ref{prop:instances}(1) gives $d^{\mathsf U}_{\max}\le d^{\mathsf U_{\mathrm R}}_{\max}+c$.

(2) A single proof of $p\cong q$ is a zigzag of $\mathsf T_\pi$ with no interior nodes, so $d^{\mathsf T_\pi}_{\mathrm{sum}}\le L_{\TT}$. Conversely, the proofs of a zigzag of $\mathsf T_\pi$ are combined by symmetry and transitivity as in the proof of Lemma~\ref{lem:extract}, with each interior program written once as an item; this gives $L_{\TT}\lea d^{\mathsf T_\pi}_{\mathrm{sum}}$. The rest is Theorem~\ref{thm:sum}.

(3) The equality holds by the definition of $D_{\TT}$; the rest is Theorem~\ref{thm:depth}.
\end{proof}

The devices that apply justifications differ. In the untyped setting it is the walking lemma: three interpreters attach a counter, increase it, and replace the program by the corresponding element of an enumeration of the relation. They read the code of their argument, and they serve every pair in the relation at a cost independent of the pair. In the typed setting it is the zigzag of Theorem~\ref{thm:zigzag}, whose interpreters cannot read code and instead contain the two endpoints and the proof; it serves one pair. This is the source of the remaining differences.

\subsection{The parameters}

\begin{proposition}[Conditioning without proofs is trivial]\label{prop:condtrivial}
$d^{\mathsf U_{\mathrm c}}_{\max}(i,j)\le c$ for all $i\cong j$, and $d^{\mathsf T^-}_{\max}(p,q)\lea0$ for all $p\cong q$.
\end{proposition}

\begin{proof}
If $\phi_i\cong\phi_j$, the map that exchanges $i$ and $j$ and fixes all other numbers is an interpreter of \cite{D}, and an index of it is computable from $(i,j)$. The typed statement is part of Theorem~\ref{thm:zigzag}.
\end{proof}

Proposition~\ref{prop:condtrivial} and Theorem~\ref{thm:justreplace} separate the two changes between the settings.

\emph{Uniform and particular justifications.} A justification of $\mathsf U_{\mathrm R}$ is uniform: one relation justifies infinitely many steps, at a cost that does not depend on the step. In particular, provable equality in a sound theory $T$ is one relation of constant complexity, and this is the collapse of the untyped metric (Proposition~\ref{prop:untypedtri}, Theorem~\ref{thm:strict}). A justification of $\mathsf T_\pi$ is particular: a proof of one equation, whose cost grows with the equation. A certified interpreter of $\mathsf T$ is uniform in form, since its certificate proves $t\,g\cong g$ for all $g$, but by Theorem~\ref{thm:justreplace} it is no cheaper than a particular proof: a code-blind interpreter can exploit its uniformity only through the values of its argument, and to move between two given programs it must contain them.

\emph{Context.} Unconditioned costs fit uniform justifications, which do not depend on the endpoints; conditioned costs fit particular ones, whose statements contain the endpoints (Remark~\ref{rem:hott}). Proposition~\ref{prop:condtrivial} shows that conditioning is meaningful only when steps must be justified by something that cannot be read off the endpoints.

\begin{table}[ht]
\centering\small
\begin{tabular}{@{}>{\raggedright\arraybackslash}p{3.6cm}>{\raggedright\arraybackslash}p{5.2cm}>{\raggedright\arraybackslash}p{5.2cm}@{}}
\toprule
& unconditioned & conditioned\\
\midrule
uniform or semantic justification & $\mathsf U$, $\mathsf U_{\mathrm R}$: collapse onto provability; oracle theory of \cite{D} & $\mathsf U_{\mathrm c}$, $\mathsf T^-$: bounded (Proposition~\ref{prop:condtrivial})\\
particular justification & $\bar{\mathsf T}$: no collapse; ultrametric; padding not free; oracle theorem conditional (Section~\ref{sec:oracle}) & $\mathsf T$, $\mathsf T_\pi$, $\mathsf T^{(k)}$: proof length and depth; cut metric; padding free\\
\bottomrule
\end{tabular}
\caption{The two parameters. The untyped metric is the upper left entry, the typed metrics of this paper the lower right.}\label{tab:params}
\end{table}

\subsection{Theorems about all justification systems}

The collapse trilemma (Theorem~\ref{thm:trilemma}) is stated for an arbitrary distance and so applies to every $d^{\mathcal J}$; Table~\ref{tab:trilemma} lists instances. Comparisons between settings are maps of justification systems.

\begin{definition}
A \emph{map} $h\colon\mathcal J\to\mathcal J'$ sends programs to programs, preserving $\cong$, and justifications to justifications, so that $j\colon a\leadsto b$ implies $h(j)\colon h(a)\leadsto h(b)$. It is \emph{$(\alpha,\beta)$-bounded} if $\kappa'(h(j)\mid h(x),h(y))\le\alpha\,\kappa(j\mid x,y)+\beta(x,y)$ for all $j$ and $x\cong y$, and similarly for node costs.
\end{definition}

\begin{lemma}\label{lem:jmap}
If $h$ is $(\alpha,\beta)$-bounded, then $d^{\mathcal J'}_{\max}(h(p),h(q))\le\alpha\,d^{\mathcal J}_{\max}(p,q)+\beta(p,q)$, and likewise for $d^{\mathrm{node}}_{\max}$ with $3\beta$ in place of $\beta$.
\end{lemma}

\begin{proof}
Apply $h$ to an optimal zigzag.
\end{proof}

The comparison theorem (Theorem~\ref{thm:compare}) is the case of the realizability map $t\mapsto s_t$, from $\bar{\mathsf T}$ or $\mathsf T^-$ to $\mathsf U$, which is $(c,c)$-bounded on $\bar{\mathsf T}$ and $(c,\,c(|x|+|y|)+c)$-bounded on $\mathsf T^-$. In the other direction, the strictness theorem (Theorem~\ref{thm:strict}) shows that the untyped distance does not bound the typed ones: provably equal programs are at bounded untyped distance, while their typed distance is not bounded by any computable function of their sizes.

\section{Comparing type theories}\label{sec:theories}

\begin{definition}
Let $\TT_1,\TT_2$ be admissible with the same programs. A nondecreasing function $f$ is a \emph{simulation overhead} of $\TT_1$ in $\TT_2$ if every proof in $\TT_1$ of an equation $\forall x\,(p\,x=q\,x)$ of conditional size $s$ relative to $(p,q)$ can be transformed into a proof in $\TT_2$ of the same equation of conditional size at most $f(s)$.
\end{definition}

If $\TT_2$ extends $\TT_1$, the identity is a simulation overhead; interpretations between theories typically give polynomial overheads.

\begin{proposition}\label{prop:sim}
If $f$ is a simulation overhead of $\TT_1$ in $\TT_2$, then $d^{\TT_2}_{\mathrm{sum}}(p,q)\lea f\bigl(c\,d^{\TT_1}_{\mathrm{sum}}(p,q)+c\lg N\bigr)$ and $D_{\TT_2}(p,q)\le f(D_{\TT_1}(p,q))+D_{\TT_1}(p,q)$.
\end{proposition}

\begin{proof}
The first bound follows from Theorem~\ref{thm:sum} for both theories. For the second, transform the proof of each step of an optimal decomposition separately; the conditional sizes of the intermediate programs do not change.
\end{proof}

\begin{claim}[Speed-up as a drop in distance]\label{claim:speedup}
Let $\TT'$ extend $\TT$ and prove the consistency of $\TT$. For every computable $f$ there are programs $p\cong q$, provably equal in both theories, with $d^{\TT}_{\mathrm{sum}}(p,q)>f\bigl(d^{\TT'}_{\mathrm{sum}}(p,q)+|p|+|q|\bigr)$.
\end{claim}

\begin{proof}[Sketch]
Apply G\"odel's speed-up theorem \cite{Godel36,Parikh} to $\Pi^0_1$ sentences, which correspond to equations between programs as in the proof of Theorem~\ref{thm:nocollapse}, and Theorem~\ref{thm:sum} in both theories. The precise form of the speed-up theorem for type theories with free conversion remains to be checked.
\end{proof}

Distances therefore depend on $\TT$, as proof lengths depend on the proof system. This is informative rather than a defect, and the fragments $\T_k$ provide a natural hierarchy in which to study it.

\section{Information channels}\label{sec:channels}

In this section $\TT$ has recursion at type $\N\to\N$.

\subsection{What an interpreter can see}

Functionals on total functions are continuous in realizability: the value of a functional depends on finitely many values of its argument \cite{KLS}, and System $\T$ functionals can be described by finite dialogue trees \cite{Escardo}. The following is the corresponding statement about syntax.

\begin{lemma}[Plugging lemma]\label{lem:plug}\st{sketch}
Let $t=\lambda g.M$ be a closed term of type $(\N\to\N)\to(\N\to\N)$ and $p=\lambda x.B$ a program. Then $\nf(t\,p)$ is obtained by substituting $p$ for $g$ in $\nf(M)$ and normalising, and every subterm of the result is built from symbols of $\nf(M)$, from instances of subterms of $B$ in which $x$ is replaced by terms of these kinds, and from numerals $\nf(p\,\bar k)$ for closed numerals $\bar k$ arising during normalisation.
\end{lemma}

\begin{proof}[Sketch]
In $\nf(M)$, $g$ occurs only at the head of applications $g\,u$, which become redexes $p\,u\to B[u/x]$. For closed $u$, $B[u/x]$ normalises to a value of $p$; otherwise the further reductions are those of hereditary substitution. A full proof must track how numerals and successors produced by $B[u/x]$ unlock recursors of $\nf(M)$, and, for richer theories, the additional reduction rules.
\end{proof}

So an interpreter has two channels of information about a program: its body, which it can only place into contexts, and finitely many of its values. A long chain of the interpreters $\lambda g.\lambda x.\,\ite{\eqf\,\bar b\,\bar b}{g\,x}{0}$, $b\in\{0,1\}$, can write any word into a program as layers at constant cost per step; by Lemma~\ref{lem:plug} no interpreter can read such layers.

\subsection{Values as a dictionary of syntax}

For a binary word $w$, let $J_\varepsilon=\lambda x.\,x$ and $J_{wb}=\lambda x.\,\R\,(J_w\,x)\,\bar b\,(\lambda n\,y.\,y)$; these terms are normal and $w$ can be read off from $J_w$. Let $\mathsf{Build}$ be a closed term with $\nf(\mathsf{Build}\,\bar n)=J_w$ whenever $n$ codes $w$, defined by recursion of type $\N\to\N$ on the length of $w$.

\begin{proposition}[Dictionary effect, unconditioned]\label{prop:dict}
Let $p$ be a program with $\nf(p\,\bar k_0)$ a code of $w$, and $q=\lambda x.\,\ite{\eqf(J_w\,x)(J_w\,x)}{p\,x}{0}$. Then $q$ is reached from $p$ by one certified step of unconditioned cost at most $\lg k_0+c$. In contrast, for $p_0=\lambda x.\,0$ and $q'=\lambda x.\,\ite{\eqf(J_w\,x)(J_w\,x)}{0}{0}$, every interpreter $t$ with $\nf(t\,p_0)=q'$ has $|t|\ge C(w)-c$.
\end{proposition}

\begin{proof}
Use
\[t=\lambda g.\lambda x.\,\ite{\eqf(\mathsf{Build}(g\,\bar k_0)\,x)(\mathsf{Build}(g\,\bar k_0)\,x)}{g\,x}{0},\]
certified by $\forall m\,(\eqf\,m\,m=1)$. For the second part, $\nf(t\,p_0)$ is computable from $t$, and $w$ from $q'$.
\end{proof}

In the conditioned distances syntax present in the endpoints is free anyway, so this channel matters only for the unconditioned ones.

\begin{conjecture}[Atomicity]\label{conj:atom}
In a program reached from $p$ by a zigzag, every maximal subterm that does not contain the input variable arises from a single interpreter of the zigzag or from $p$, up to information bounded by a constant.
\end{conjecture}

\subsection{Values as a source of proofs}

Values can also supply proofs, which are not present in the endpoints; in the conditioned distances this is the channel that matters.

\begin{claim}[Self-listing functions]\label{claim:selflist}
Let $W$ be a weak system, such as primitive recursive arithmetic, whose soundness for equations between programs $\TT$ proves by a proof of fixed size. There is a function $f$ definable in $\TT$, with a program $p_f$, whose values list pairs $(q_k,\rho_k)$ of programs $q_k$ and proofs $\rho_k$ in $W$ that $q_k$ computes $f$, such that $d_{\max}(p_f,q_k)\lea\lg k$.
\end{claim}

\begin{proof}[Sketch]
The function $f$ is obtained by a diagonal construction that is primitive recursive on syntax. An interpreter can build the required data from a value of $f$, check $\rho_k$ by computation, which is free, and apply the soundness lemma for $W$.
\end{proof}

So collapse can return in the typed setting only where self-knowledge, a function whose values supply proofs about its own programs, meets a reflection principle provable in $\TT$. Listing all proofs of $W$ in order of length gains nothing, since the index of a proof of length $\ell$ costs about $\ell$.

\section{Oracles}\label{sec:oracle}

Give the interpreters, but not the programs, a constant $X$ of type $\N\to\N$ with the reduction rule $X\,\bar n\to\overline{X(n)}$, and certificates in $\TT$ extended by $X$ without axioms. We write $d^X$ for the resulting distances. Let $z(w)=\lambda x.\,\ite{\eqf(J_w\,x)(J_w\,x)}{0}{0}$ and $p_0=\lambda x.\,0$.

\begin{conjecture}[Junk lower bound]\label{conj:junk}
$\bar d_{\max}(p_0,z(w))\ge C(w)-c$ for every word $w$, for certified and uncertified interpreters.
\end{conjecture}

\begin{lemma}\label{lem:oraclestep}
For every $N$, $z(X\restriction N)$ is reached from $p_0$ by one step of unconditioned size at most $\lg N+c$ using the oracle, certified by a proof that does not mention $X$.
\end{lemma}

\begin{proof}
Let $\mathsf{Seq}\,\bar N$ normalise, using the oracle, to the code of $X(0)\cdots X(N-1)$, and take $\lambda g.\lambda x.\,\ite{\eqf(\mathsf{Build}(\mathsf{Seq}\,\bar N)\,x)(\mathsf{Build}(\mathsf{Seq}\,\bar N)\,x)}{g\,x}{0}$, certified by $\forall m\,(\eqf\,m\,m=1)$.
\end{proof}

\begin{theorem}[Oracle theorem, conditional]\label{thm:oracle}
Assume Conjecture~\ref{conj:junk}. If $X$ is not computable, then $\bar d_{\max}(p_0,q)-\bar d^X_{\max}(p_0,q)$ is unbounded over programs $q\cong p_0$.
\end{theorem}

\begin{proof}
Otherwise $C(X\restriction N)-c\le\bar d_{\max}(p_0,z(X\restriction N))\le\bar d^X_{\max}(p_0,z(X\restriction N))+c\le\lg N+c'$ for all $N\ge1$, and $X$ is computable by Chaitin's theorem \cite{Chaitin}.
\end{proof}

Oracles definable in $\TT$ change nothing, since their definitions can be inlined. Let $C_{\TT}(w)$ be the least size of a closed term of $\TT$ whose normal form codes $w$, and call $X$ \emph{$\TT$-trivial} if $C_{\TT}(X\restriction N)\le C_{\TT}(N)+c$ for all $N$. Then $\TT$-definable implies $\TT$-trivial, which implies computable by Chaitin's theorem.

\begin{question}
Is every $\TT$-trivial sequence $\TT$-definable? Does every sequence that is not $\TT$-trivial change the unconditioned distance?
\end{question}

For the conditioned distances Lemma~\ref{lem:oraclestep} gives no advantage, since the junk is present in the endpoint. An oracle supplies syntax, which conditioning makes free, and cannot supply proofs without a reflection principle.

\begin{conjecture}\label{conj:oraclecond}
For certified interpreters, $d^X_{\mathrm{sum}}\eqa d_{\mathrm{sum}}$ and $d^{X,\mathrm{node}}_{\max}\eqa d^{\mathrm{node}}_{\max}$ for every oracle $X$.
\end{conjecture}

\section{The interest of a lemma}\label{sec:interest}

\subsection{Gain}

Let $\ell$ be a lemma provable in $\TT$, and $\TT+\ell$ the theory in which $\ell$ may be used as an axiom at the cost of its statement.

\begin{definition}
The \emph{gain} of $\ell$ on a pair of programs is $\mathrm{gain}_\ell(p,q)=L_{\TT}(p,q)-L_{\TT+\ell}(p,q)$.
\end{definition}

\begin{proposition}\label{prop:gain}
$0\le\mathrm{gain}_\ell(p,q)\le|\text{shortest proof of }\ell\text{ in }\TT|+c$.
\end{proposition}

\begin{proof}
An extra axiom cannot lengthen proofs. A proof in $\TT+\ell$ becomes a proof in $\TT$ by proving $\ell$ once and using it as a hypothesis.
\end{proof}

A lemma saves at most what it costs to prove. Over pairs of programs of size at most $n$ one may define $\mathrm{depth}(\ell)$ as the length of its shortest proof, $\mathrm{reach}_n(\ell)$ as the average gain divided by the depth, and $\mathrm{interest}_n(\ell)=\mathrm{depth}(\ell)\cdot\mathrm{reach}_n(\ell)$. Short lemmas used everywhere have small depth, and hard isolated facts small reach. Since gains of sets of lemmas are not additive, the gains form a cooperative game, to which the Shapley value \cite{Shapley} assigns a canonical attribution of interest to individual lemmas. In the untyped metric these notions are empty: every provable lemma is already free.

\subsection{Relation to work on interestingness}

Measures of this kind are being studied actively. Aksenov, Bodnia, Freedman and Mulligan \cite{ABFM} argue that human mathematics is distinguished by its compressibility through nested definitions and lemmas, and measure on Lean's Mathlib library how statements and proofs unwrap. Recent work defines intrinsic interestingness as proof difficulty relative to statement length and relates it to downstream utility \cite{Discover}, and further accounts relate the value of mathematics to compression \cite{BengioMalkin,Schmidhuber}. These works take proof length, or proof length relative to statement length, as a starting point. The contribution of the present framework is a justification of that starting point: proof length given the statement is what remains of a natural computability-theoretic metric once its collapse is removed (Theorems~\ref{thm:sum} and \ref{thm:strict}), the conditioning on the statement is forced by Theorem~\ref{thm:trilemma}, and the cut inequality describes how such lengths compose. The convention that computation is free is Barendregt's Poincaré principle \cite{BarendregtBarendsen}, whose scope is itself debated \cite{Kerber}.

\begin{example}[A toy model]
For programs $\lambda x.\,a_1(x)+\dots+a_k(x)$ with fixed summands, where the only reasoning step is the exchange of neighbouring summands at cost $1$, $L(p,q)$ is the number of inversions between the orderings. The lemma that any block of $m$ consecutive summands may be reversed has depth $m(m-1)/2$, and its gain on pairs differing by such a reversal is $m(m-1)/2-O(m)$. Everything here is computable, so the model can serve as a test bed.
\end{example}

\section{Scope and limitations}\label{sec:scope}

Both metrics measure what it takes to see that two programs agree, not how differently they compute. Two differently written versions of one algorithm are at logarithmic distance in the conditioned typed metric, while different algorithms are separated by the size of the argument connecting them, typically their correctness proofs; insertion sort and selection sort, which have short correctness proofs, are relatively close. Separating algorithms by how they compute requires operational content in the notion of meaning. Since $\TT$ is a parameter, a natural first step is a cost-aware type theory \cite{calf}, in which interpreters would also have to preserve cost behaviour. Algorithmic identity in the sense of a step-by-step correspondence of computations \cite{BDG} is beyond the reach of both metrics.

The typed distances depend on $\TT$ and on the convention of Remark~\ref{rem:search}, and they are cut metrics rather than metrics. By Theorem~\ref{thm:trilemma} the last point is unavoidable for any distance with cheap padding and no collapse.

\section{Open problems}\label{sec:open}

\begin{enumerate}
\item Prove a lower bound for the conditioned $d_{\max}$ without node charges, first for affine interpreters (Remark~\ref{rem:blowup}).
\item Prove the core conjecture, the plugging lemma in full, the atomicity conjecture and the junk lower bound (Conjectures~\ref{conj:core}, \ref{conj:atom}, \ref{conj:junk}, Lemma~\ref{lem:plug}).
\item Develop the theory of cut metrics: do the self-similarity of levels and the topos-theoretic filtration have analogues for cost-graded equality (Remark~\ref{rem:structure})?
\item Make the class of copying conventions precise and decide whether it has an optimal member up to $\eqa$ (Remark~\ref{rem:nocopyinv}). Determine whether feasible proof lengths of different degrees agree up to $\eqa$ when proof checking is feasible, and characterise the pairs on which $L_{\TT}$ and $L^{(k)}_{\TT}$ differ (Section~\ref{sec:invariance}).
\item Complete the speed-up claim and study the hierarchy $\T_k$ (Claim~\ref{claim:speedup}).
\item Carry out the self-listing construction and determine how it depends on $\TT$ (Claim~\ref{claim:selflist}).
\item Settle the oracle questions of Section~\ref{sec:oracle}.
\item Develop the identity-type reading: the untyped metric as the cost of paths in a higher inductive type, costs of paths between paths, and a filtered version in which paths of cost at most $n$ form a type.
\item Study interest in the depth version, and compare the measures of Section~\ref{sec:interest} with those of \cite{ABFM,Discover} on formal libraries.
\item Study the metric over cost-aware type theories, and at types where parametricity restricts interpreters.
\end{enumerate}

\section*{Statement on the use of AI}
This work was developed in extended conversation with Claude, an AI model by Anthropic. The model proposed and drafted definitions, results and proofs, searched the literature, and wrote much of the text and the \LaTeX\ source. The author directed the work and made the main conceptual choices. The proofs have not yet been checked by the author in full, and no specialist has reviewed them; results are labelled as proved, claimed or conjectured accordingly. Several references were given from memory and remain to be checked.

\end{document}